\documentclass[conference]{IEEEtran}

\usepackage{cite}
\usepackage[utf8]{inputenc}
\usepackage[T1]{fontenc}
\usepackage{amsmath,amssymb,amsfonts}
\usepackage{graphicx}
\usepackage{textcomp}
\usepackage{xcolor}
\usepackage{url}
\usepackage{booktabs}
\usepackage{multirow}
\usepackage{microtype}
\usepackage[hidelinks]{hyperref} 

\hypersetup{
pdftitle={MultiCover: Cross-Cultural and Cross-Instrumental Music Cover Generation},
pdfsubject={cs.SD, eess.AS},
pdfkeywords={Cover Song Generation, Cross-cultural adaptation, Transfer Learning, Sequential adaptation, Greek Music},
pdfauthor={Gerasimos Markantonatos, Charilaos Papaioannou, Alexandros Potamianos},
}
\newif\ifanon
\anonfalse
\newcommand{\anonurl}[1]{%
  \ifanon\textit{[link anonymized for review]}\else\url{#1}\fi}
\begin{document}

\title{MultiCover: Cross-Cultural and Cross-Instrumental\\Music Cover Generation}

\author{\IEEEauthorblockN{Gerasimos Markantonatos}
\IEEEauthorblockA{\textit{School of Electrical and Computer Engineering} \\
\textit{National Technical University of Athens}\\
Athens, Greece}
\and
\IEEEauthorblockN{Charilaos Papaioannou}
\IEEEauthorblockA{\textit{School of Electrical and Computer Engineering} \\
\textit{National Technical University of Athens}\\
\textit{Institute for Language and Speech Processing, Athena Research Center}\\
Athens, Greece}
\and
\IEEEauthorblockN{Alexandros Potamianos}
\IEEEauthorblockA{\textit{School of Electrical and Computer Engineering} \\
\textit{National Technical University of Athens}\\
Athens, Greece}
}

\maketitle

\begin{abstract}
We present MultiCover, a framework for generating music covers across both cultural domains and instruments. Our framework provides a foundation for music arrangement systems that can bridge diverse musical traditions and instrumentation styles. Building on the recent Pop2Piano model for piano cover generation, we extend its capabilities in three key directions: (1) developing Greek2Piano through fine-tuning on our new Greek music dataset to adapt to Greek repertoire; (2) creating Pop2Guitar by adapting the model using a guitar covers dataset; and (3) introducing an evaluation methodology that leverages pre-trained cover identification and acoustic music understanding models for objective quality assessment. Our experiments demonstrate that MultiCover successfully generalizes to new cultural and instrumental domains, with Greek2Guitar suggesting cross-domain adaptability. Quantitative evaluation indicates that generated covers maintain essential musical characteristics of the original pieces while adapting to target stylistic conventions, improving over baselines, most clearly in melodic fidelity. All datasets are made publicly available. 
\end{abstract}

\begin{IEEEkeywords}
Cover song generation, cross-cultural adaptation, transfer learning, sequential adaptation, Greek music
\end{IEEEkeywords}

\section{Introduction}
\label{sec:intro}

Music cover generation is the process of creating a new version of an existing song across different instruments and musical traditions. A key challenge in this field is that covers are often unavailable for specific instrument-genre combinations, particularly outside popular Western music. Cover generation requires deep musical knowledge covering theory, structure and rhythmic idioms, along with instrument-specific expertise, essentially a creative translation process that requires significant domain knowledge \cite{percival2015song2quartet, ariga2017song2guitar}.

Despite recent advances, existing systems like Pop2Piano \cite{choi2023pop2piano} have primarily focused on generating piano covers within the pop music genre, leaving significant gaps for other musical traditions and instruments. These approaches are further limited by the scarcity of publicly available paired datasets and the lack of standardized evaluation methodologies. Our work addresses these limitations by extending cover generation to Greek musical traditions and guitar instrumentation, supported by new datasets and objective evaluation protocols.

We present MultiCover, a framework for generating music covers across cultural domains and instruments, with the following contributions:

\begin{itemize}
    \item \textbf{GreekSong2Piano dataset\footnote{\anonurl{https://github.com/gerasmark/GreekSong2Piano-Dataset}}:} A new dataset of 659 Greek songs accompanied by piano covers in audio and MIDI formats, with manual annotations capturing genre-specific traits and lyrical content.
    
    \item \textbf{Pop2Guitar dataset\footnote{\anonurl{https://github.com/gerasmark/Pop2Guitar-Dataset}}:} A dataset of 40 pop songs and corresponding guitar covers arranged by diverse musicians, enabling extension beyond piano-centric approaches.
    
    \item \textbf{MultiCover framework:} A unified approach for \emph{cross-cultural} and \emph{cross-instrumental} cover generation, enabling adaptation across stylistic and instrumental domains through transfer learning.

    \item \textbf{Objective evaluation methodology:} An evaluation protocol leveraging pre-trained \emph{cover song identification} and \emph{acoustic music understanding} models to objectively assess generated covers.
\end{itemize}

\section{Related Work}
\label{sec:related}

Automatic Music Transcription (AMT) provides a foundation for cover generation, as both involve converting audio signals to symbolic representations \cite{benetos2018automatic}. For piano, large-scale datasets like MAESTRO \cite{hawthorne2018enabling} and MAPS \cite{emiya2010maps} have enabled significant transcription advances \cite{hawthorne2017onsets, hawthorne2021sequence, kong2021high, gardner2021mt3}. Similarly, guitar transcription has progressed through specialized datasets like GuitarSet \cite{xi2018guitarset} and GAPS \cite{riley2024gaps}, often adapting pretrained piano models \cite{riley2024high}. While AMT aims to faithfully reproduce performed notes, cover generation enables artistic interpretation and stylistic transformation, requiring models that can operate beyond their original training domains.

The broader field of music transformation includes style transfer, altering elements such as tone and harmony while preserving melody and rhythm, using techniques from one-shot learning \cite{cifka2020groove2groove} to transformer-based architectures\footnote{\url{https://openai.com/index/musenet/}} \cite{lu2018transferring, choi2020encoding}. 

Complementing this, music reduction arranges pieces for smaller ensembles while maintaining essential content, evolving from rule-based approaches \cite{chiu2009automatic, onuma2010piano, takamori2019audio} to neural models \cite{hoshi2022versatile}. These approaches inform our work by demonstrating techniques for preserving core musical structures while adapting to new contexts.

Evaluating generated covers presents a significant challenge that we address through cover song identification (CSI) techniques. CSI research detects alternative renditions of songs despite variations in timbre, tempo, structure, and arrangement \cite{serra2010audio}, evolving from hand-crafted features \cite{serra2008chroma, serra2009cross} to neural architectures \cite{yu2019temporal, yu2020learning, du2021bytecover, du2022bytecover2, liu2023coverhunter}. These models effectively measure similarity between covers and originals, making them valuable for objective evaluation of generated covers.

Previous cover generation systems include string quartet arrangements using probabilistic models \cite{percival2015song2quartet} and guitar cover generation using hidden Markov models \cite{ariga2017song2guitar}, with limited evaluation methodologies. Recently, Pop2Piano introduced a data-driven transformer-based model trained on synchronized pop-piano pairs using the T5 architecture \cite{choi2023pop2piano, raffel2020exploring}. However, these approaches remain constrained to popular genres with piano as the primary output instrument. Our work extends Pop2Piano across cultural and instrumental domains while introducing robust evaluation metrics.

\section{Datasets}
\label{sec:datasets}

The field of cover generation lacks readily available datasets, primarily due to the high costs associated with creating high-quality collections. No synchronized song-instrument cover datasets with time-aligned annotations exist for diverse instruments and musical traditions. Existing resources, such as the Piano Cover Synchronized to Pop Audio (PSP) Dataset \cite{choi2023pop2piano} and the POP909 Dataset \cite{wang2020pop909}, focus exclusively on piano arrangements of pop songs. To address this limitation, we develop two new datasets expanding cover generation to new cultural and instrumental domains.

\subsection{GreekSong2Piano Dataset}
\label{ssec:greek2piano}

The GreekSong2Piano Dataset consists of 659 Greek songs with corresponding piano covers in both audio and MIDI formats, accompanied by manually annotated metadata capturing genre-specific traits and lyrical content. The collection comprises approximately 41 hours of music with corresponding audio tracks available on YouTube and MIDI representations transcribed using a state-of-the-art piano transcription model \cite{kong2021high}, which achieves an onset F1 score of 96.72\% on the MAESTRO dataset.

The dataset spans 8 distinct Greek music genres as classified by Makris et al. \cite{makris2014greek}: Rembetiko (19 tracks), Laiko (163), Entexno (142), Modern Laiko (152), Rock (40), Hip Hop/R\&B (6), Pop (74), and Enallaktiko (63). These genres encompass traditional styles with distinctive rhythmic patterns, lyrical forms, and harmonic approaches that differ from Western pop music, presenting unique challenges for cover generation systems. All samples are available on YouTube with their YouTube IDs included in a CSV file along with the genre annotations, while the corresponding lyrical content is preserved in text files.

We partitioned the dataset using an 80-10-10 split, yielding 523 pairs for training, 64 for validation, and 72 for testing, enabling robust model development and evaluation.

\subsection{Pop2Guitar Dataset}
\label{ssec:pop2guitar}

The Pop2Guitar Dataset comprises 40 Western pop songs paired with corresponding guitar covers, created by a diverse group of arrangers. This resource extends cover generation beyond piano to one of the world's most widely played instruments. The dataset contains approximately 2.52 hours of music with corresponding audio tracks available on YouTube and MIDI files available on MuseScore. Each song is identified by its YouTube ID, while the associated MIDI content is linked through MuseScore URLs, all organized within a CSV file.

Given the limited size of our dataset, we employed 5-fold cross validation. The dataset was randomly partitioned into 5 folds, with each fold serving as the test set once while the remaining 4 folds were used for training. This approach maximizes the use of our limited data while providing more reliable performance estimates than a single train-test split.

\subsection{Preprocessing Pipeline}
\label{ssec:preprocessing}

Our preprocessing pipeline consists of three critical components following the methodology established in \cite{choi2023pop2piano}:

\begin{enumerate}
    \item \textbf{Synchronization}: Aligning source songs with corresponding covers using dynamic time warping on chroma features, ensuring precise temporal correspondence.

    \item \textbf{Beat Extraction}: Extracting rhythmic information essential for maintaining musical coherence, particularly important for Greek music with its complex time signatures.

    \item \textbf{Quality Filtering}: Removing low-quality samples based on alignment confidence scores and audio quality metrics to ensure clean training data.
\end{enumerate}

These datasets enable the exploration of cover generation across both cultural boundaries (via Greek music) and instrumental domains (via guitar arrangements), addressing significant gaps in existing cover generation research.

\begin{figure}[t]
  \centering
  \includegraphics[width=\columnwidth]{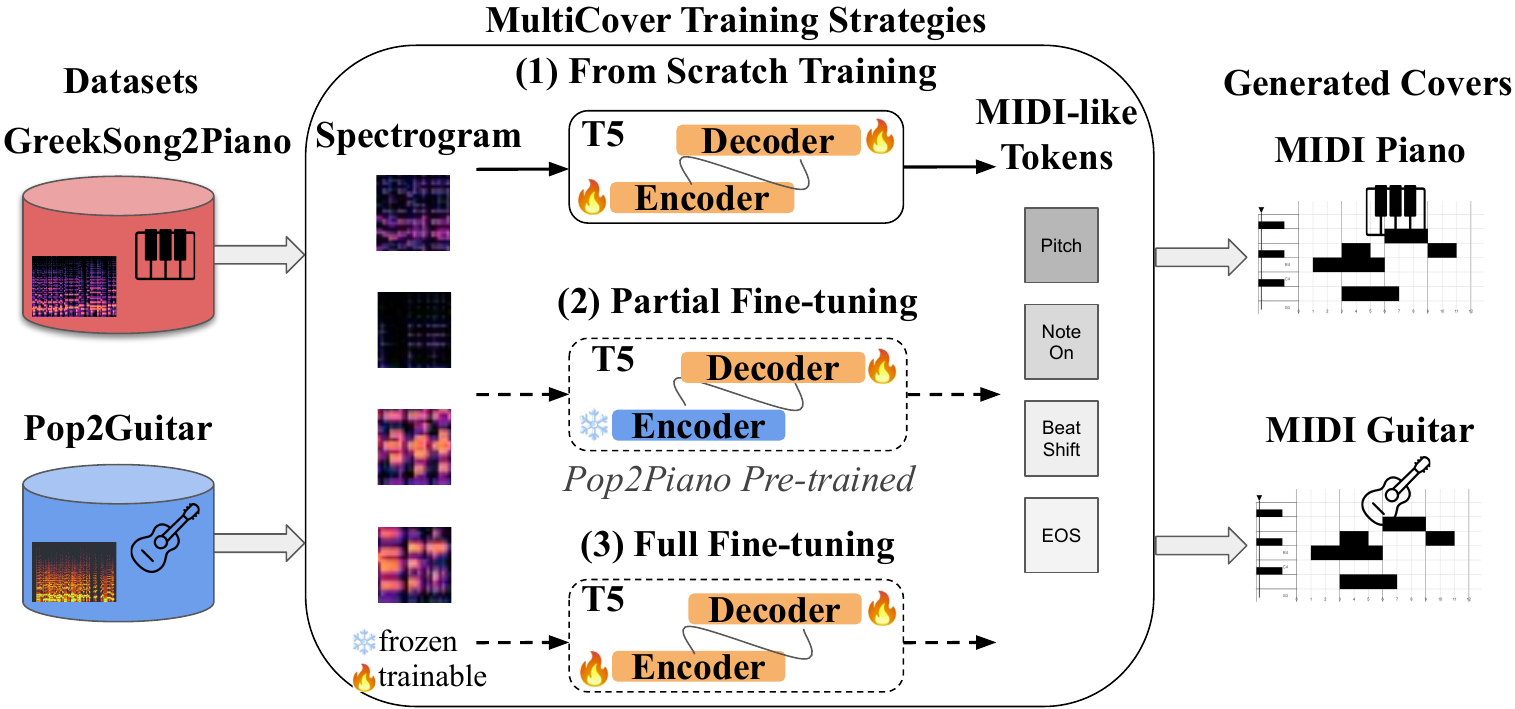}
  \caption{MultiCover training strategies. Covers are generated from GreekSong2Piano and Pop2Guitar datasets using (1) from-scratch training with a T5 model, (2) partial fine-tuning of a pre-trained Pop2Piano decoder, and (3) full fine-tuning of both encoder and decoder.}
  \label{fig:multicover}
\end{figure}

\section{Methodology}
\label{sec:methodology}

This section details our model architecture, training strategies, experimental setup, and evaluation methodology.

\subsection{Model Architecture}
\label{ssec:model_architecture}

Our framework builds upon the Pop2Piano model \cite{choi2023pop2piano}, which uses a T5 architecture \cite{raffel2020exploring}---an encoder-decoder Transformer that follows the design principles in \cite{vaswani2017attention}. The model employs relative positional embeddings rather than absolute ones \cite{raffel2020exploring}, differentiating it from related work like MT3 \cite{gardner2021mt3}. It features standard Transformer self-attention blocks in both encoder and decoder components, with greedy autoregressive decoding for output generation.

We use the T5 ``small'' configuration comprising 59.1 million parameters distributed across 6 encoder layers, 6 decoder layers, and a language modeling head. This size balances computational efficiency with expressive capacity.

For guitar generation, we adapt the model by modifying the target output from piano to guitar MIDI while keeping the input representation (spectrogram) unchanged. While the pre-trained Pop2Piano model handles all 128 MIDI pitch values, we focus on the 49 notes in the typical guitar range (E2--E6, MIDI notes 40--88). Additionally, we change the MIDI rendering instrument from acoustic grand piano (program 1) to acoustic nylon-string guitar (program 25). 

\subsection{Training Strategies}
\label{ssec:training_strategies}

We investigate three distinct training strategies and an exploratory sequential extension to adapt the Pop2Piano model to new cultural and instrumental domains:

\subsubsection{From-Scratch Training} We initialize the entire architecture with random weights and train all 59.1 million parameters using only domain-specific datasets. This baseline approach evaluates how much musical knowledge can be learned solely from limited domain-specific data without transfer from pre-existing models.

\subsubsection{Partial Fine-Tuning} To address data scarcity, we implement a transfer learning approach that leverages knowledge embedded in the pre-trained Pop2Piano model. We freeze the encoder layers, responsible for extracting musical features from audio spectrograms, and selectively unfreeze decoder layers that generate instrument-specific outputs. Through experiments, we found that unfreezing the final two decoder layers and language modeling head (11.7M parameters) provides optimal balance between adaptation capacity and generalization, while keeping 47.4M parameters frozen. We also tested unfreezing only the final decoder layer and head (6.5M trainable parameters), but found it less effective.

\subsubsection{Full Fine-Tuning} Our most comprehensive adaptation strategy updates all 59.1M parameters of the pre-trained Pop2Piano model. This approach offers greater flexibility than partial fine-tuning but requires more computational resources and careful regularization to prevent catastrophic forgetting of useful pre-trained knowledge.

\subsubsection{Sequential Fine-Tuning} As an exploratory extension, we investigate a multi-stage adaptation path: first from Western pop piano to Greek piano, then from Greek piano to guitar. This layered transfer approach (referred to as Greek2Guitar) serves as a proof of concept for incremental cross-domain adaptation across both cultural and instrumental boundaries.

\subsection{Experimental Setup}
\label{ssec:experimental_setup}

For all training runs, we select the checkpoint with the lowest validation loss for evaluation.

\subsubsection{From-Scratch Training} Based on empirical testing and previous studies \cite{gardner2021mt3, choi2023pop2piano}, we use the AdaFactor optimizer \cite{shazeer2018adafactor} with a learning rate of $10^{-3}$. The Greek2Piano model trains for 3000 epochs (best checkpoint at epoch 544), while the Pop2Guitar model trains for 2000 epochs (best at epoch 1974). Both models exhibit overfitting beyond these points, with the effect particularly pronounced for Pop2Guitar due to the limited dataset size.

\subsubsection{Partial Fine-Tuning} For Greek2Piano, we perform a learning rate sweep over $\{10^{-3}, 10^{-4}, 10^{-5}\}$ and identify $10^{-3}$ as optimal. The model trains for 200 epochs, with the best checkpoint at epoch 165. For Pop2Guitar, a similar sweep determines $10^{-4}$ to be most effective, with training conducted for 1000 epochs and the best checkpoint at epoch 929.

\subsubsection{Full Fine-Tuning} Both Greek2Piano and Pop2Guitar models use the same configuration as the from-scratch setup. Greek2Piano trains for 500 epochs (best checkpoint at epoch 164), while Pop2Guitar trains for 1000 epochs (best at epoch 174).

\subsubsection{Sequential Fine-Tuning} We begin with the best Greek2Piano model from full fine-tuning and further adapt it to the Pop2Guitar dataset using both partial and full fine-tuning approaches. In both cases, we train for 1000 epochs with a learning rate of $10^{-4}$, selecting the best validation checkpoints at epoch 929 for partial fine-tuning and epoch 169 for full fine-tuning.

\subsection{Evaluation Methodology}
\label{ssec:evaluation}

\begin{table*}[t]
    \caption{Comprehensive Evaluation of Piano and Guitar Cover Generation. Higher values for MCA, MERT Similarity, Similarity to Original, Coherence, and Listener Enjoyment indicate better performance. Lower values for CSI ($Q_{\max}$) and CoverHunter Distance indicate better performance. Subjective assessment results are reported as average with 95\% confidence intervals.}
    \label{tab:combined_results}
    \centering
    \small
    \setlength{\tabcolsep}{3pt}
    \resizebox{\textwidth}{!}{%
    \begin{tabular}{@{}llccccccc@{}}
        \toprule
        & & \multicolumn{4}{c}{\textbf{Objective Metrics}} & \multicolumn{3}{c}{\textbf{Subjective Assessment}} \\
        \cmidrule(lr){3-6} \cmidrule(lr){7-9}
        \textbf{Task} & \textbf{Model} & \textbf{MCA ($\uparrow$)} & \textbf{CSI ($Q_{\max}$) ($\downarrow$)} & \textbf{CoverHunter ($\downarrow$)} & \textbf{MERT Sim. ($\uparrow$)} & \textbf{Similarity ($\uparrow$)} & \textbf{Coherence ($\uparrow$)} & \textbf{Enjoyment ($\uparrow$)} \\
        \midrule
        \multirow{6}{*}{Greek2Piano}
        & Pop2Piano \cite{choi2023pop2piano} & 0.363 $\pm$ 0.019 & 0.075 $\pm$ 0.017 & 0.159 $\pm$ 0.015 & 0.808 $\pm$ 0.007 & 2.29 $\pm$ 0.20 & 2.60 $\pm$ 0.26 & 2.40 $\pm$ 0.25 \\
        & Greek2Piano-Scratch & 0.372 $\pm$ 0.020 & 0.100 $\pm$ 0.020 & 0.175 $\pm$ 0.012 & 0.802 $\pm$ 0.008 & 1.81 $\pm$ 0.21 & 2.42 $\pm$ 0.26 & 1.97 $\pm$ 0.21 \\
        & Greek2Piano-Partial & \textbf{0.443 $\pm$ 0.021} & 0.068 $\pm$ 0.017 & 0.155 $\pm$ 0.013 & 0.809 $\pm$ 0.007 & 2.67 $\pm$ 0.22 & 2.60 $\pm$ 0.23 & 2.46 $\pm$ 0.24 \\
        & Greek2Piano-Full & 0.439 $\pm$ 0.022 & \textbf{0.064 $\pm$ 0.013} & \textbf{0.146 $\pm$ 0.013} & \textbf{0.811 $\pm$ 0.009} & \textbf{2.94 $\pm$ 0.21} & \textbf{2.91 $\pm$ 0.23} & \textbf{2.72 $\pm$ 0.25} \\
        \cmidrule(l){2-9}
        & Human Piano & 0.389 $\pm$ 0.029 & 0.093 $\pm$ 0.028 & 0.142 $\pm$ 0.014 & 0.794 $\pm$ 0.017 & 4.06 $\pm$ 0.23 & 3.94 $\pm$ 0.25 & 3.78 $\pm$ 0.28 \\
        & Human Piano (Audio) & -- & 0.087 $\pm$ 0.026 & 0.134 $\pm$ 0.013 & 0.834 $\pm$ 0.007 & -- & -- & -- \\
        \midrule
        \multirow{4}{*}{Pop2Guitar}
        & Pop2Guitar-Scratch & 0.189 $\pm$ 0.016 & 0.576 $\pm$ 0.105 & 0.181 $\pm$ 0.030 & 0.735 $\pm$ 0.007 & 1.54 $\pm$ 0.28 & 1.77 $\pm$ 0.27 & 1.54 $\pm$ 0.24 \\
        & Pop2Guitar-Partial & 0.358 $\pm$ 0.043 & \textbf{0.152 $\pm$ 0.050} & \textbf{0.153 $\pm$ 0.010} & 0.781 $\pm$ 0.016 & \textbf{2.56 $\pm$ 0.29} & \textbf{2.50 $\pm$ 0.28} & \textbf{2.29 $\pm$ 0.31} \\
        & Pop2Guitar-Full & \textbf{0.363 $\pm$ 0.042} & 0.169 $\pm$ 0.062 & 0.156 $\pm$ 0.014 & \textbf{0.783 $\pm$ 0.024} & 2.27 $\pm$ 0.25 & 2.35 $\pm$ 0.26 & 2.06 $\pm$ 0.26 \\
        \cmidrule(l){2-9}
        & Human Guitar & 0.288 $\pm$ 0.018 & 0.211 $\pm$ 0.053 & 0.168 $\pm$ 0.022 & 0.777 $\pm$ 0.014 & 3.13 $\pm$ 0.26 & 2.87 $\pm$ 0.34 & 2.71 $\pm$ 0.33 \\
        \bottomrule
    \end{tabular}}
\end{table*}

We evaluate generated covers using metrics that assess both similarity to the original song and adherence to stylistic conventions:

\subsubsection{Melody Chroma Accuracy (MCA)} This metric \cite{raffel2014mir_eval} evaluates the similarity between monophonic melody sequences, essential for determining whether a cover resembles the original song. Following \cite{choi2023pop2piano}, we compute MCA between vocals extracted by Spleeter \cite{hennequin2020spleeter} and the top melodic line from the cover MIDI (extracted using the skyline algorithm). We calculate melody contours using Librosa \cite{mcfee2015librosa} and pYIN \cite{mauch2014pyin} with a 44.1\,kHz sample rate and 1024-sample hop length.

\subsubsection{Cover Song Identification (CSI)} We employ two CSI-based metrics:
\begin{enumerate}
    \item $Q_{\max}$ \cite{serra2009cross}: Assesses harmonic similarity between the generated cover and reference, with lower values indicating closer matches. We convert generated MIDI to audio using FluidSynth, then calculate similarity using ChromaCoverID\footnote{\url{https://github.com/albincorreya/ChromaCoverId}}.

    \item CoverHunter Distance: We leverage a state-of-the-art CSI model (CoverHunter-128) \cite{liu2023coverhunter} to extract discriminative embeddings from original recordings and covers, then calculate cosine distance between them, quantifying content similarity.
\end{enumerate}

\subsubsection{Embedding-based Similarity} We use MERT (Music undERstanding model with large-scale self-supervised Training) \cite{li2023mert}, a self-supervised model for acoustic music understanding. Specifically, we employ the MERT-v1-95M model, averaging hidden states across both time and the 12 representation layers to create a unified embedding vector for each audio sample. We then calculate cosine similarity between original songs and generated covers, capturing both fine-grained acoustic details and broader harmonic structures.

Together, these metrics provide a comprehensive evaluation of cover quality from complementary perspectives, assessing melodic fidelity, harmonic coherence, and overall musical similarity.

\section{Results}
\label{sec:results}

\subsection{Performance Analysis Across Evaluation Metrics}
\label{ssec:metrics_analysis}

Table~\ref{tab:combined_results} presents a comprehensive evaluation of our cover generation models using both objective metrics and subjective assessments. The objective metrics, i.e., MCA, CSI similarity ($Q_{\max}$), CoverHunter embedding distance, and MERT embedding similarity, provide complementary perspectives on generation quality, assessing melodic fidelity, harmonic coherence, and overall acoustic similarity.

For piano covers, both fine-tuning strategies improve over the Pop2Piano baseline and the from-scratch model, most clearly in MCA. Full fine-tuning achieves the best mean $Q_{\max}$ (0.064), CoverHunter distance (0.146), and MERT similarity (0.811), while partial attains the highest MCA (0.443), with full fine-tuning close behind (0.439). Relative to Pop2Piano, full fine-tuning improves MCA by 20.9\%, $Q_{\max}$ by 14.7\%, and CoverHunter distance by 8.2\%, though only the MCA gain lies outside the 95\% CIs. The from-scratch model, trained exclusively on GreekSong2Piano, reaches an MCA comparable to the baseline (0.372 vs.\ 0.363, within the confidence intervals) but has worse mean scores on all harmonic and embedding-based metrics. This indicates that domain-specific data alone is not sufficient, and that transferring knowledge from the pre-trained model is important for adapting to Greek music.

In the guitar generation task, the gap between transfer learning and from-scratch training is more pronounced. The from-scratch model, trained on only 40 guitar cover pairs, performs poorly (0.189 MCA, 0.576 $Q_{\max}$, 0.181 CoverHunter distance), whereas fine-tuning nearly doubles MCA and reduces $Q_{\max}$ by roughly 74\%. The two fine-tuning strategies perform comparably: partial fine-tuning achieves the best $Q_{\max}$ (0.152) and CoverHunter distance (0.153), while full fine-tuning is marginally ahead on MCA (0.363 vs.\ 0.358) and MERT similarity (0.783 vs.\ 0.781), with all differences within the confidence intervals. Given that partial fine-tuning updates only 11.7M parameters, it offers an efficient choice when paired data are scarce.

It is worth noting that our fine-tuned models score higher than human-created covers on several objective metrics, despite human covers receiving clearly superior subjective ratings. For guitar, both fine-tuned models obtain better mean scores than the human covers on all four metrics (e.g., MCA of 0.363 vs.\ 0.288). For piano, full fine-tuning has better means than the human covers on MCA (0.439 vs.\ 0.389), $Q_{\max}$ (0.064 vs.\ 0.093), and MERT similarity (0.811 vs.\ 0.794), while human covers retain a slight advantage in CoverHunter distance (0.142 vs.\ 0.146). This apparent contradiction reflects a fundamental difference in approach: our models are trained to reproduce the source material faithfully, whereas human arrangers prioritize artistic interpretation, introducing reharmonizations, ornamentations, and instrument-specific idioms that enhance expressiveness but reduce measurable similarity to the original. This is consistent with the original Pop2Piano study \cite{choi2023pop2piano}, where human arrangements also scored lower on computational metrics yet higher in listening tests. These metrics should therefore be interpreted as measures of content preservation rather than of overall musical quality, which motivates complementing them with subjective evaluation.

Interestingly, when the same human performances are evaluated directly in their recorded audio form (\textit{Human Piano (Audio)}), all three applicable metrics improve over their MIDI-rendered counterparts ($Q_{\max}$: 0.087 vs.\ 0.093; CoverHunter: 0.134 vs.\ 0.142; MERT: 0.834 vs.\ 0.794). In this form, human covers achieve the lowest mean CoverHunter distance and the highest MERT similarity of all systems, although full fine-tuning still obtains a better $Q_{\max}$ (0.064). This discrepancy suggests that the transcription--preprocessing--rerendering pipeline introduces degradations that penalize human covers in particular. The large MERT gain likely also reflects the timbral difference between a real piano recording and a synthesized rendering, to which embedding-based metrics are sensitive.

\begin{table}[t]
\centering
\caption{Subjective evaluation results for the \textit{Greek2Guitar} task. Metrics include \textbf{SI} (Similarity), \textbf{CO} (Coherence), and \textbf{LE} (Listener Enjoyment), rated on a 1--5 scale. Higher values indicate better performance. Results are reported as average with 95\% confidence intervals.}
\label{tab:greek2guitar}
\setlength\tabcolsep{2.8pt}
\resizebox{\columnwidth}{!}{%
\begin{tabular}{@{}llccc@{}}
    \toprule
    \textbf{Task} & \textbf{Model} & \textbf{SI ($\uparrow$)} & \textbf{CO ($\uparrow$)} & \textbf{LE ($\uparrow$)} \\
    \midrule
    \multirow{4}{*}{Greek2Guitar}
        & Base (No Fine-tuning) & 2.37 $\pm$ 0.32 & 2.10 $\pm$ 0.31 & 1.90 $\pm$ 0.29 \\
        & Sequential-Partial & \textbf{3.31 $\pm$ 0.33} & \textbf{3.00 $\pm$ 0.33} & \textbf{3.00 $\pm$ 0.33} \\
        & Sequential-Full & 3.19 $\pm$ 0.28 & 2.67 $\pm$ 0.29 & 2.50 $\pm$ 0.29 \\
        \cmidrule(l){2-5}
        & Human (Greek Guitar) & 4.17 $\pm$ 0.28 & 3.85 $\pm$ 0.31 & 3.65 $\pm$ 0.38 \\
    \bottomrule
\end{tabular}}
\end{table}

\subsection{User Perception and Subjective Quality Assessment}
\label{ssec:user_perception}

Our user study involved 26 participants, all native Greek listeners familiar with Greek music, most with some
basic music training but none professional musicians. They evaluated 10-second excerpts from test set songs across three dimensions: Similarity to Original (SI), Musical Coherence (CO), and Listener Enjoyment (LE). Excerpts were presented anonymously in randomized order to ensure unbiased assessment.

\begin{figure}[t]
  \centering
  \includegraphics[width=\columnwidth]{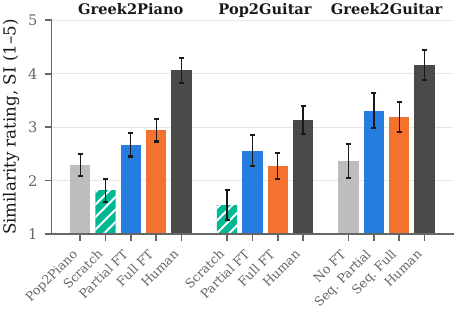}
  \caption{Listener similarity ratings (mean with 95\% CI) across tasks.}
  \label{fig:similarity}
\end{figure}

The subjective evaluation results in Table~\ref{tab:combined_results} are broadly consistent with our objective metrics. Fig.~\ref{fig:similarity} summarizes the similarity ratings across all three tasks. For piano covers, the full fine-tuning approach received the highest ratings among automatic systems across all dimensions
(reported as average with 95\% confidence intervals: SI: 2.94±0.21, CO: 2.91±0.23, LE: 2.72±0.25) though still below the human benchmark, and above both the Pop2Piano baseline and the from-scratch model. This suggests that fine-tuning enhances not only technical metrics but also perceived musicality and enjoyment.

The guitar models show a similar pattern but with more pronounced differences. The from-scratch model scored poorly on all measures (SI: 1.54±0.28, CO: 1.77±0.27, LE: 1.54±0.24), while fine-tuned models achieved substantially higher ratings, with the partial fine-tuning approach rated numerically highest for similarity (2.56±0.29) and coherence (2.50±0.28).

Most notably, our exploratory sequential fine-tuning experiment (Greek2Guitar) suggests the potential of layered domain adaptation. The partial fine-tuned sequential model achieved the highest similarity rating (3.31±0.33) among the Greek2Guitar models, below the human benchmark (4.17±0.28). This suggests that the knowledge transfer path—from Western pop piano to Greek piano to guitar—may capture musical characteristics that enhance the perceived quality of generated covers.

These results collectively support the MultiCover framework’s effectiveness and indicate that domain-specific adaptation strategies improve both objective and subjective quality of generated covers across cultural and instrumental boundaries.

\section{Conclusion}
\label{sec:conclusion}

We presented MultiCover, a framework for generating music covers across both cultural domains and instruments. Our contributions include the creation of two new datasets: GreekSong2Piano with 659 Greek songs paired with piano covers, and Pop2Guitar with 40 pop songs paired with guitar covers. We developed domain-specific models through various training strategies including from-scratch training, partial fine-tuning, and full fine-tuning, and explored cross-domain adaptation through our Greek2Guitar experiment. Our comprehensive evaluation, using both objective metrics (MCA, CSI, CoverHunter distance, MERT similarity) and subjective user studies, demonstrates that our framework successfully adapts to target domains with the fine-tuned models generally outperforming baselines. The results highlight the effectiveness of transfer learning in addressing the data scarcity challenge, particularly for guitar covers where our fine-tuned models nearly doubled MCA over from-scratch training despite limited training data. Additionally, our sequential fine-tuning experiment shows promising results for layered domain adaptation, suggesting a viable path for generating covers across both cultural and instrumental boundaries simultaneously.

Future research should explore expanded cultural domains and musical styles beyond the Greek and Western pop traditions examined in this work. Greek music, with its distinctive modal systems and rhythmic patterns, provided an effective test case for cross-cultural adaptation, but the principles demonstrated here could extend to other traditions with unique characteristics, such as Indian classical music, Arabic maqam systems, or East Asian musical forms. Such extensions would further test the generalizability of transfer learning approaches across more diverse musical parameters.

The development of more sophisticated evaluation methodologies remains a critical area for advancement. While our objective metrics provide valuable quantitative assessment, they cannot fully capture the subjective aesthetic qualities that make music meaningful to listeners. Future work should investigate perceptually-grounded metrics that better align with human judgments of musical quality, potentially through culturally-informed evaluation frameworks that account for stylistic conventions of target traditions. Additionally, larger and more diverse datasets for underrepresented instruments and musical traditions would significantly enhance the capabilities of cover generation systems, moving beyond the piano-centric paradigm that has dominated this field. Finally, since our outputs are rendered with basic General MIDI soundfonts, higher-quality, instrument-specific synthesis could yield more realistic renderings. For guitar, coupling MultiCover with a MIDI-to-tablature model~\cite{midi2tab} is a step towards playability-aware generation, producing covers that guitarists can directly perform.

We hope that our work will help attract more attention to the challenging problem of music cover generation and inspire new research on musical cross-cultural exchange through computational approaches. By bridging diverse musical traditions and instrumental forms, systems like MultiCover could ultimately contribute to both creative applications and deeper computational understanding of musical translation across cultural boundaries.

\section*{AI Usage Disclosure}
AI tools were not used, or were used only for routine spelling and grammar corrections and minor language improvements.

\bibliographystyle{IEEEtran}
\bibliography{strings,refs}

\end{document}